\documentclass[twocolumn]{aastex701}
\usepackage{tikz}
\usepackage{graphicx}
\usetikzlibrary{shadows,arrows,positioning,calc,fit}
\pgfdeclarelayer{background}
\pgfdeclarelayer{foreground}
\pgfsetlayers{background,main,foreground}
\usepackage{placeins}
\usepackage{amsmath}
\usepackage{xcolor}
\usepackage{array}
\usepackage{tabularx}
\usetikzlibrary{decorations.pathreplacing}

\newcommand{\eg}{{e.g.},}

\definecolor{figurepurple}{HTML}{7E63B6}
\definecolor{figurepurplelight}{HTML}{EEE7F7}
\definecolor{figurepurplemid}{HTML}{CDBCE8}

\tikzstyle{materia}=[
  draw=figurepurple,
  fill=figurepurplelight,
  text=black,
  text width=6.0em,
  text centered,
  minimum height=1.5em,
  drop shadow
]
\tikzstyle{etape}=[
  materia,
  align=center,
  text width=10em,
  minimum width=12em,
  minimum height=3em,
  drop shadow
]
\tikzstyle{linepart}=[draw, thick, color=figurepurple, dotted]
\tikzstyle{line}=[draw, thick, color=figurepurple, dotted]

\newcommand{\background}[5]{
  \begin{pgfonlayer}{background}
    \path (#1.west |- #2.north)+(-0.5,0.25) coordinate (#5-left);
    \path (#3.east |- #4.south)+(+0.5,-0.25) coordinate (a2);
    \path[fill=figurepurple!8, draw=figurepurplemid, dashed]
      (#5-left) rectangle (a2);
    \path let \p1 = (#5-left), \p2 = (a2) in coordinate (#5-leftmid) at (\x1, {(\y1+\y2)/2});
    \path let \p1 = (#5-left), \p2 = (a2) in coordinate (#5-bottommid) at ({(\x1+\x2)/2}, \y2);
    \path (#3.east |- #2.north)+(0,0.25)--(#1.west |- #2.north) node[midway] (#5-n) {};
    \path (#3.east |- #2.south)+(0,-0.35)--(#1.west |- #2.south) node[midway] (#5-s) {};
    \path (#3.east |- #2.north)+(0.7,0)--(#3.east |- #4.south) node[midway] (#5-w) {};
  \end{pgfonlayer}
}

\tikzstyle{box}=[
  draw=figurepurple,
  fill=figurepurplelight,
  text=black,
  align=center,
  text width=13em,
  minimum width=15em,
  minimum height=3.0em,
  drop shadow
]
\tikzstyle{spectrumbox}=[
  draw=figurepurple,
  fill=figurepurplelight,
  text=black,
  align=center,
  minimum width=3.4em,
  minimum height=9.5em,
  drop shadow
]
\tikzstyle{smallbox}=[
  draw=figurepurple,
  fill=white,
  text=black,
  align=center,
  text width=10.5em,
  minimum width=11.5em,
  minimum height=1.9em
]
\tikzstyle{widebox}=[
  draw=figurepurple,
  fill=figurepurplelight,
  text=black,
  align=center,
  text width=16em,
  minimum width=18em,
  minimum height=3.2em,
  drop shadow
]
\tikzstyle{wideinner}=[
  draw=figurepurple,
  fill=white,
  text=black,
  align=center,
  text width=16em,
  minimum width=18em,
  minimum height=1.9em
]
\tikzstyle{arrow}=[draw, thick, color=figurepurple, dotted]
\tikzstyle{softarrow}=[draw, thick, color=figurepurple!85, dotted, shorten >=1.5pt, shorten <=1.5pt]

\newcommand{\groupbox}[5]{
  \begin{pgfonlayer}{background}
    \path (#1.west |- #2.north)+(-0.45,0.3) coordinate (#5-left);
    \path (#3.east |- #4.south)+(+0.45,-0.3) coordinate (#5-right);
    \path[fill=figurepurple!8, draw=figurepurplemid, dashed]
      (#5-left) rectangle (#5-right);
    \path let \p1=(#5-left), \p2=(#5-right) in
      coordinate (#5-bottommid) at ({(\x1+\x2)/2},\y2);
  \end{pgfonlayer}
}

\begin{document}

\title{A Machine Learning Approach to Meteorite Spectral Classification}

\correspondingauthor{Tanish Parida}

\author[orcid=0009-0008-5510-8816,gname=Tanish, sname='Parida']{Tanish Parida}
\affiliation{Acton-Boxborough Regional High School, Acton, MA 01720, USA}
\email[show]{tanish.parida@gmail.com}

\author[orcid=0000-0003-0331-338X,gname=Sulagna, sname='Saha']{Sulagna Saha}
\affiliation{Department of Computer Science, Mount Holyoke College, South Hadley, MA 01075, USA}
\email{saha23s@mtholyoke.edu}

\author[orcid=0000-0001-8889-8692, gname=Thomas,sname='Burbine']{Thomas H. Burbine}
\affiliation{Department of Physics \& Astronomy, Mount Holyoke College, South Hadley, MA 01075, USA}
\email{tburbine@mtholyoke.edu}

\author[orcid=0000-0003-4272-793X, gname=M. Darby,sname='Dyar']{M. Darby Dyar}
\affiliation{Planetary Science Institute, Tucson, AZ 85719, USA}
\email{mdyar@psi.edu}

\begin{abstract}
Linking asteroid reflectance spectra to mineralogically characterized meteorite analogs offers a path toward an asteroid classification grounded in composition rather than spectral similarity alone. Previous machine-learning work demonstrated the feasibility of this approach using eight broad meteorite groups. Here, we investigate whether newer methods can resolve finer distinctions among spectrally similar meteorite groups, thereby providing a foundation for more mineralogically specific classification of asteroid spectra in future work. Our curated dataset comprises 1,310 spectra from the RELAB database, interpolated over 0.34--2.495~$\mu$m, normalized at 0.80~$\mu$m, and assigned to 16 groups. We first reproduce the established 8-group classification before evaluating the more detailed 16-group framework. We compare four classical discriminant models, four modern machine-learning baselines, and three variants of the Random Convolutional Kernel Transform (ROCKET). To address class imbalance, principal component analysis (PCA)-based augmentation and the Synthetic Minority Oversampling Technique (SMOTE) are applied exclusively to the training folds within a five-fold cross-validation framework, thereby preventing data leakage. For the 16-group classification, standard ROCKET combined with PCA-based augmentation achieves the best performance, with a balanced accuracy of 0.812. This result exceeds the best classical-model balanced accuracy of 0.738 and demonstrates the value of random convolutional features for distinguishing mineralogically similar meteorite groups based on localized absorption features and continuum slopes. The resulting framework provides a more detailed alternative to broad meteorite groupings and a foundation for future evaluation using asteroid spectra.
\end{abstract}

\section{Introduction}

Meteorites are classified according to their composition \citep[\eg][]{weisberg2006meteorites}, whereas asteroid taxonomies rely largely on reflectance spectra measured at visible and near-infrared wavelengths \citep[\eg][]{demeo2009extension}. Most meteorites are fragments of asteroids and thus provide physical samples of otherwise inaccessible parent bodies. Their compositions can be determined directly in the laboratory and linked to diagnostic absorption features in their reflectance spectra \citep[\eg][]{gaffey1976spectral}. Because meteorites of the same type have similar compositions, they also tend to have similar reflectance spectra. Meteorite spectra therefore provide compositionally labeled, though imperfect, reference data for interpreting remote observations of asteroids \citep[\eg][]{dyar2023ml}. Comparing asteroid spectra with these laboratory reference spectra can help identify possible meteorite analogs and infer the mineralogy of asteroid surfaces.

Historically, asteroid taxonomies such as the Bus-DeMeo classification have relied heavily on principal component analysis (PCA) to cluster asteroids based on their spectral slopes and absorption features, and these empirical frameworks have significant limitations. In particular, the Bus-DeMeo taxonomy has many problems with classes with subtle distinctions, requiring visual inspection to classify approximately 40\% of meteorite spectra into asteroid classes \citep{burbine2024compilation}. This makes the resulting taxonomy subjective with an unconstrained accuracy. Most importantly, because these traditional taxonomies are created only from unlabeled asteroid spectra, they do not have a direct link to the physical mineralogy and chemistry of the asteroids they describe \citep[\eg][]{dyar2023ml}.

Accurately classifying meteorites based on their reflectance spectra provides critical insights into their mineralogical composition and, by extension, the surfaces of asteroids, which are the parent bodies of almost all meteorites and can currently only be sampled by returned material. Only three near-Earth asteroids [(25143) Itokawa, (162173) Ryugu, and (101955) Bennu] have had samples successfully returned to Earth \citep[\eg][]{nakamura2011itokawa, yada2022samples, lauretta2024maps}.

Establishing a spectroscopy-based taxonomy allows researchers to draw direct compositional relationships between specific meteorites and their theoretical parent asteroids. For example, the distinctive spectral signatures of howardite, eucrite, and diogenite (HED) meteorites with varying abundances of pyroxene and plagioclase strongly link them to the basaltic crust of the asteroid Vesta \citep[\eg][]{mccord1970asteroid,mcsween2013hed}. Using these established connections allows for a much more accurate evaluation of how solid matter is distributed throughout the main asteroid belt.

While recent applications of machine learning have attempted to automate asteroid taxonomy, many of these efforts utilize unsupervised algorithms trained exclusively on unlabeled telescopic data. Because these models lack a compositional ground truth, they cannot directly give mineralogical insights into the clusters they generate. Laboratory meteorite spectra offer a complementary supervised approach because labels derived from mineralogical and chemical analyses can be used to train and evaluate classification models \citep{dyar2023ml}. This mineralogical classification would allow both the compositional structure of the asteroid belt \citep[\eg][]{demeo2014solar, jenniskens2025review} and the destructive nature of any potentially impacting asteroid \citep[\eg][]{wheeler2024risk} to be better understood.

In this study, we evaluate a range of machine-learning approaches for classifying laboratory meteorite reflectance spectra. We first test our new models using the established 8-group classification scheme \citep{dyar2023ml} and then apply them to a more detailed 16-group framework. We compare classical discriminant models, modern machine-learning baselines, and variants of the Random Convolutional Kernel Transform (ROCKET). We also evaluate PCA- and SMOTE-based augmentation within a five-fold cross-validation framework designed to prevent data leakage. Our primary objective is to determine whether convolutional feature extraction can improve the class-balanced classification of compositionally similar meteorite groups and provide a foundation for the future classification of asteroid spectra.

\section{Background}

The formal classification of asteroids based on spectroscopy has gradually evolved over the past several decades. Early taxonomic systems, such as the framework initiated by \citet{chapman1975}, established foundational divisions based on albedo and basic absorption band strengths, grouping bodies into broad categories like lower-albedo ``C-types'' and higher-albedo ``S-types.'' \citet{tholen1984} greatly expanded this taxonomy using visible-wavelength data from the Eight-Color Asteroid Survey, which \citet{bell1989} subsequently attempted to link to varying degrees of planetary heating, dividing classes into primitive, metamorphic, and igneous super-classes. The modern standard, however, was developed by \citet{bus2002a} using CCD spectra and later extended into the near-infrared by \citet{demeo2009extension} to create the current Bus-DeMeo taxonomy. This taxonomy categorizes objects by visually identifying clusters within principal component analysis space to draw linear decision rules.

To overcome the limitations of visual clustering, modern approaches have increasingly applied machine learning to spectroscopic data \citep[\eg][]{penttila2021taxonomy, colazo2022zero, mahlke2022asteroid}. However, because those asteroid-based models rely on unlabeled data, our research instead builds upon two foundational studies that successfully established laboratory meteorite reflectance spectra as a viable, labeled training dataset. \citet{dyar2023ml} demonstrated that meteorite spectra can serve as highly effective ground-truth proxies for evaluating asteroid belt compositions. Using a dataset of 1,422 meteorite spectra from the Reflectance Experiment Laboratory (RELAB) \citep{RELAB}, they evaluated four classical machine learning models: Logistic Regression (LR), Support Vector Machines (SVM), Quadratic Discriminant Analysis (QDA), and Kernel Fisher Discriminant Analysis (KFDA). They noted that separating all existing meteorite classes was difficult for these classical models, because classes separated only by minor differences are often spectrally inseparable. To manage this spectral variance and lack of training data from rarer classes, they consolidated the meteorites into eight broad classes based on shared mineralogical properties. Their results indicated that Logistic Regression was the most effective classifier, achieving an overall accuracy of approximately 0.92. This study demonstrated the feasibility of grounding asteroid classification in meteorite composition, but its broad groupings necessarily combined several mineralogically distinct meteorite classes.

More recently, \citet{nath2025metnet} advanced the field by applying deep learning architectures to the same problem. In their study, they developed ``MetNet,'' a deep learning model trained on a larger dataset of 1,781 meteorite samples. Rather than relying on classical linear boundaries, their network analyzed spectral features such as absorption bands, symmetry, band centers, inflection points, and overall continuum slope. MetNet achieved a robust validation accuracy of 0.93 when classifying meteorites into nine groups. This result demonstrated the potential of nonlinear architectures for meteorite spectral classification. However, its reported accuracy is not directly comparable with that of \citet{dyar2023ml} because the studies used different datasets, class definitions, and evaluation procedures. More importantly, strong performance across broad groups does not establish whether reflectance spectra can reliably resolve finer distinctions among mineralogically similar meteorite classes, particularly when the available classes are highly imbalanced.

The present study addresses this gap by first benchmarking the models against the established 8-group framework and then evaluating a more granular 16-group classification. We compare the four classical discriminant models used by \citet{dyar2023ml} with four modern machine-learning baselines and three variants of the Random Convolutional Kernel Transform (ROCKET). To address class imbalance, we evaluate PCA-based augmentation and the Synthetic Minority Oversampling Technique (SMOTE) \citep{SMOTE}, applying each exclusively within the training folds of a five-fold cross-validation framework to prevent data leakage. The central question is therefore not simply whether meteorite spectra can be classified, but how reliably reflectance spectra can distinguish mineralogically defined meteorite groups at a finer level of classification. Demonstrating this discriminatory capability using laboratory meteorite spectra is a necessary step before testing the more detailed framework on asteroid spectra.

\section{Data and Methods} \label{sec:preprocessing}
\subsection{Interpolation and Normalization}

We analyzed spectra compiled by \citet{dyar2023ml} and \citet{burbine2024compilation} from the RELAB (Reflectance Experiment LABoratory) spectral dataset \citep{RELAB}, excluding lunar and Martian meteorites. The least terrestrially weathered spectra were chosen from visible inspection or notes in the RELAB database, for a total of 1,310 spectra.

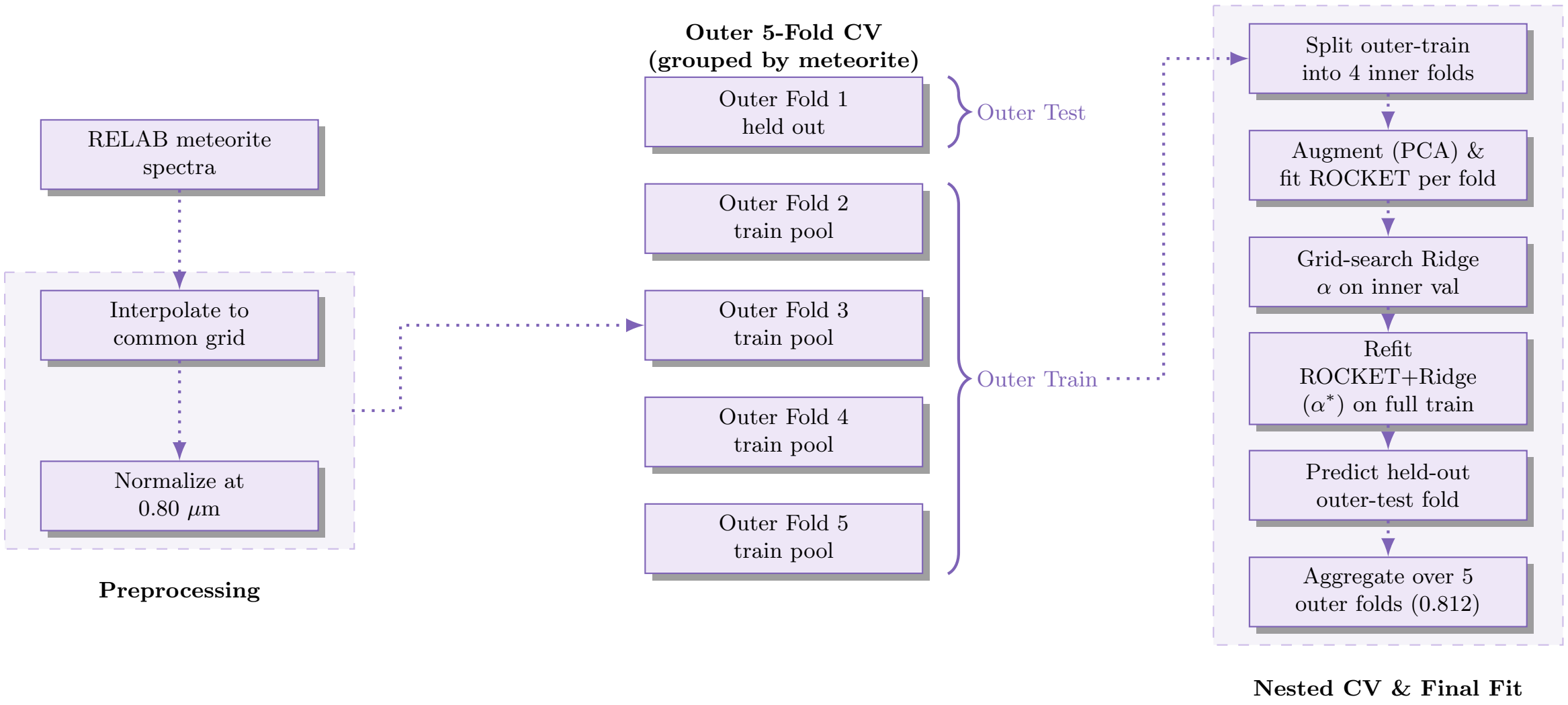
\begin{figure*}
\begin{center}
\begin{tikzpicture}[scale=0.7,transform shape]
\begin{scope}[xshift=-4cm]
  \node (p1) [etape] at (0,2.4) {RELAB meteorite\\spectra};
  \node (p2) [etape] at (0,0) {Interpolate to\\common grid};
  \node (p3) [etape] at (0,-2.4) {Normalize at\\0.80 $\mu$m};
  \draw [linepart, -latex] (p1.south) -- (p2.north);
  \draw [linepart, -latex] (p2.south) -- (p3.north);
  \background{p2}{p2}{p3}{p3}{bk1}
  \node[font=\small\bfseries, text=black] at ($(bk1-bottommid) + (0,-0.6cm)$) {Preprocessing};

  \node (f1) [etape] at (8.5,3.0) {Outer Fold 1\\held out};
  \node (f2) [etape] at (8.5,1.5) {Outer Fold 2\\train pool};
  \node (f3) [etape] at (8.5,0) {Outer Fold 3\\train pool};
  \node (f4) [etape] at (8.5,-1.5) {Outer Fold 4\\train pool};
  \node (f5) [etape] at (8.5,-3.0) {Outer Fold 5\\train pool};
\node[font=\small\bfseries, text=black, align=center] at ($(f1.north) + (0,0.4cm)$) {Outer 5-Fold CV\\(grouped by meteorite)};
  \coordinate (prepBend) at ($(bk1-w)+(0.8cm,0)$);
  \draw [line, -latex] (bk1-w) -- (prepBend) -- (prepBend |- f3.west) -- (f3.west);
  \draw [decorate, decoration={brace,amplitude=6pt}, color=figurepurple, thick]
    ($(f1.north east)+(0.35cm,0)$) -- ($(f1.south east)+(0.35cm,0)$)
    node[midway,right=8pt,text=figurepurple] (validationLabel) {\small Outer Test};
  \draw [decorate, decoration={brace,amplitude=6pt}, color=figurepurple, thick]
    ($(f2.north east)+(0.35cm,0)$) -- ($(f5.south east)+(0.35cm,0)$)
    node[midway,right=8pt,text=figurepurple] (trainingLabel) {\small Outer Train};

  \node (p20) [etape] at (17,3.75) {Split outer-train\\into 4 inner folds};
  \node (p21) [etape] at (17,2.25) {Augment (PCA) \&\\fit ROCKET per fold};
  \node (p22) [etape] at (17,0.75) {Grid-search Ridge\\$\alpha$ on inner val};
  \node (p23) [etape] at (17,-0.75) {Refit ROCKET+Ridge\\($\alpha^*$) on full train};
  \node (p24) [etape] at (17,-2.25) {Predict held-out\\outer-test fold};
  \node (p25) [etape] at (17,-3.75) {Aggregate over 5\\outer folds (0.812)};
  \coordinate (trainBend) at ($(trainingLabel.east)+(0.8cm,0)$);
  \draw [line, -latex] (trainingLabel.east) -- (trainBend) -- (trainBend |- p20.west) -- (p20.west);
  \draw [linepart, -latex] (p20.south) -- (p21.north);
  \draw [linepart, -latex] (p21.south) -- (p22.north);
  \draw [linepart, -latex] (p22.south) -- (p23.north);
  \draw [linepart, -latex] (p23.south) -- (p24.north);
  \draw [linepart, -latex] (p24.south) -- (p25.north);
  \background{p20}{p20}{p25}{p25}{bk2}
  \node[font=\small\bfseries, text=black] at ($(bk2-bottommid) + (0,-0.6cm)$) {Nested CV \& Final Fit};
\end{scope}
\end{tikzpicture}
\end{center}
\caption{The workflow for preprocessing meteorite reflectance spectra and the nested, meteorite-grouped cross-validation used to obtain the reported 0.81 balanced accuracy: an outer 5-fold split holds one fold out entirely as test, while an inner 4-fold split of the remaining training pool is used only to select the Ridge regularization strength before the final refit.}
\label{fig:preprocessing}
\end{figure*}

\begin{figure*}[t!]
    \centering
    \includegraphics[width=\linewidth]{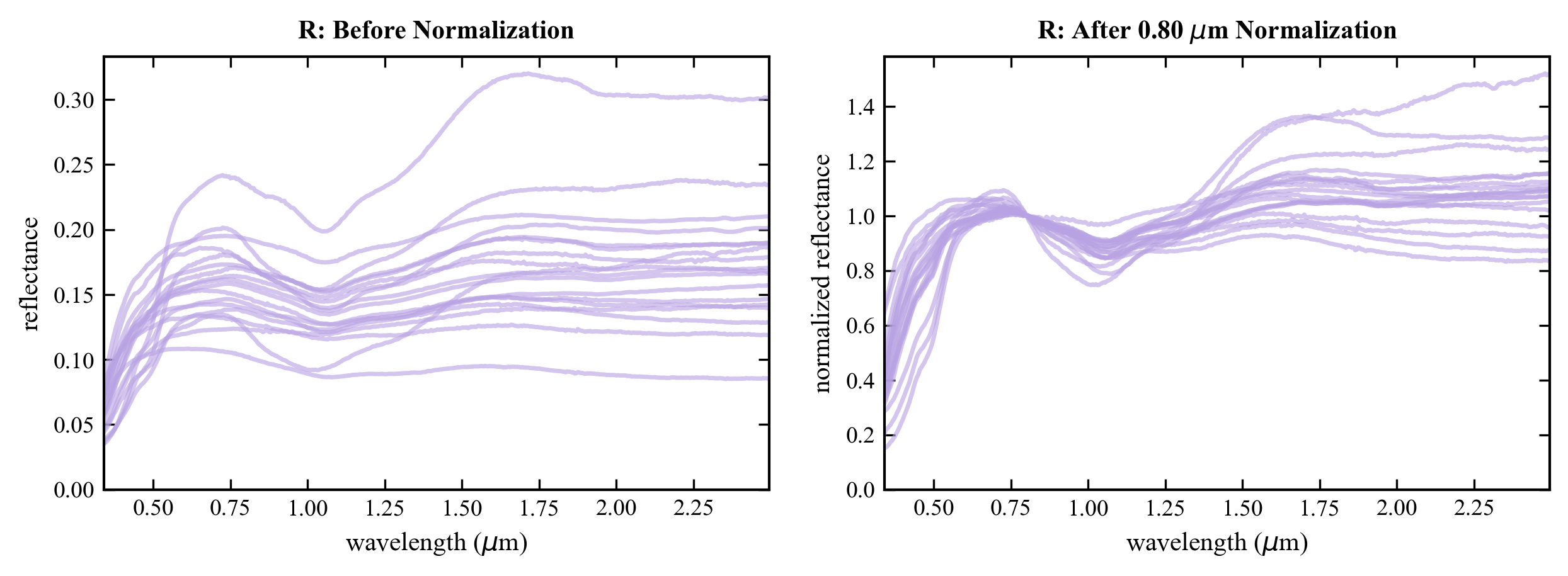}
    \caption{The R meteorite class before (left) and after (right) normalization at 0.80~$\mu$m.}
    \label{normala}
\end{figure*}

Our workflow for preparing the data for machine learning is shown in Figure~\ref{fig:preprocessing}. Because the original spectra were collected using different instruments and wavelength intervals, each spectrum was linearly interpolated onto a common grid \citep{demeo2009extension} extending from 0.34 to 2.495~$\mu$m at regular intervals of 0.005~$\mu$m. This procedure produced 432 wavelength channels for every spectrum. Each spectrum was then normalized to its reflectance at 0.80~$\mu$m. Normalization at 0.80~$\mu$m produced slightly higher classification accuracy than normalization at the commonly used wavelength of 0.55~$\mu$m. Figure~\ref{normala} illustrates the R-class spectra before and after normalization at 0.80~$\mu$m.

Linear interpolation places spectra acquired using different instruments and wavelength-sampling schemes onto a common wavelength grid, providing consistent dimensionality and wavelength alignment for all model inputs. This standardization is particularly important for future comparisons between laboratory meteorite spectra and telescopic asteroid spectra, which may have different wavelength coverage and spectral resolution. Normalization reduces sensitivity to multiplicative differences in overall reflectance caused by observation geometry, illumination conditions, and sample properties such as grain size.

Although normalization does not eliminate all albedo-related information, it reduces the models' sensitivity to overall brightness and encourages them to rely more heavily on spectral shape, including diagnostic absorption-band depths and continuum slopes that are more directly related to mineralogy.

\subsection{Meteorite Class Grouping}
Our sample consists of 1,310 spectra distributed across sixteen groups. \citet{dyar2023ml} consolidated twenty meteorite classes into eight broad groups based on shared mineralogical properties, spectral similarities, and sample availability. The present study refines that framework to investigate whether reflectance spectra contain sufficient information to distinguish formally recognized meteorite groups at a finer level of classification. The 16-group framework was constructed using established meteorite classifications and mineralogical relationships \citep{weisberg2006meteorites, burbinebook}, rather than by assuming that every group would necessarily be spectrally separable.

Several of the broad groups defined by \citet{dyar2023ml} were subdivided into their constituent meteorite groups. CO and CV were treated separately, as were CK, R, and brachinite, and EH, EL, and aubrite. Treating these as separate groups does not presume that their reflectance spectra are readily distinguishable. Indeed, laboratory studies have found substantial mineralogical and spectral overlap between CO and CV chondrites \citep{eschrig2021co_cv}. Their inclusion as separate groups therefore provides a direct test of whether the models can recover distinctions that may be difficult to identify using conventional spectral parameters.

The H/L/LL/ureilite group of \citet{dyar2023ml} was divided into H, L/LL, and ureilite. Ureilites are carbon-bearing primitive achondrites with olivine-pyroxene assemblages that differ substantially from those of ordinary chondrites \citep{weisberg2006meteorites, burbinebook}. Among the ordinary chondrites, H chondrites were separated because their greater metallic-iron abundance and distinct silicate compositions affect their spectral slopes and absorption features. L and LL chondrites were retained as a combined group because their mineralogical and spectral properties overlap substantially, making some members difficult to distinguish spectroscopically \citep{dunn2010ordinary}.

The CM/C2/CR group was divided into a combined C1/2-ung and CM group and a separate CR group. CM and many C1/2-ung chondrites have experienced extensive aqueous alteration and contain abundant phyllosilicates \citep{weisberg2006meteorites}. CR chondrites are generally less aqueously altered and retain greater abundances of metallic iron \citep{krot2002cr, morlok2013cr}. Laboratory measurements have also identified spectral differences between CR chondrites and other carbonaceous-chondrite groups, including differences in the position of the 1-\micron\ absorption band \citep{eschrig2021co_cv}. These mineralogical and spectral differences provide a justification for evaluating CR as a separate group.

Other classes were retained as combined groups where further subdivision would impose poorly supported boundaries on closely related or spectrally overlapping materials. Howardites, eucrites, and diogenites were retained as the HED group because most are associated with the differentiated asteroid Vesta and form a related suite containing varying proportions of pyroxene and plagioclase \citep{mcsween2013hed}. Acapulcoites and lodranites were retained as a single group because they are thought to originate from a common parent body and represent different degrees of partial melting of related precursor material \citep{mccoy1997primitive}. Their spectral properties also overlap substantially and are controlled largely by variations in olivine and pyroxene composition and abundance \citep{lucas2019acapulcoite}. Following \citet{dyar2023ml}, IAB and IIAB meteorites were retained as a combined iron group.

Table~\ref{tab:mineralogies} summarizes the relationship between the eight groups defined by \citet{dyar2023ml} and the sixteen groups evaluated in this study, together with their principal mineralogical components. The distribution of spectra across these sixteen groups is substantially imbalanced: while majority classes such as HED, L/LL, and C1/2-ung \& CM account for the largest shares of the dataset, several minority classes comprise comparatively few physical samples. These counts describe the availability of laboratory spectra, not the relative abundance of asteroid types in the main belt. Meteorites are filtered by delivery to Earth and survival during interplanetary transit and atmospheric entry; fragile materials, including some carbonaceous chondrites, are less likely to survive as recoverable meteorites. Terrestrial weathering, sample recovery, and laboratory curation further shape which specimens are available for study. Thus, the class frequencies in this dataset should be interpreted as sample availability rather than as an estimate of asteroid population frequencies \citep{Shober2025}. This representation disparity motivates the data augmentation strategies described in Section~\ref{sec:augmentation}.

\begin{table*}[t]
\centering
\small
\begin{tabular*}{\textwidth}{@{\extracolsep{\fill}}lll}
\hline \noalign{\vspace{0.5ex}}
\textbf{Dyar Group} & \textbf{Our Group(s)} & \textbf{Representative Minerals} \\[0.5ex]
\hline \noalign{\vspace{0.5ex}}
CM/C2/CR        & C1/2-ung \& CM        & phyllosilicates, tochilinite, magnetite \\
                & CR                    & phyllosilicates, metallic iron, olivine, low-Ca pyroxene \\[0.5ex]
\hline \noalign{\vspace{0.5ex}}
CO/CV           & CO                    & olivine, low-Ca pyroxene, troilite \\
                & CV                    & olivine, low-Ca pyroxene, troilite, magnetite \\[0.5ex]
\hline \noalign{\vspace{0.5ex}}
CK/R/Brachinite & CK                    & olivine, low-Ca pyroxene, high-Ca pyroxene, magnetite \\
                & R                     & olivine, low-Ca pyroxene \\
                & Brachinite            & olivine, high-Ca pyroxene \\[0.5ex]
\hline \noalign{\vspace{0.5ex}}
H/L/LL/Ureilite & H                     & olivine, low-Ca pyroxene, high-Ca pyroxene, metallic iron \\
                & L/LL                  & olivine, low-Ca pyroxene, high-Ca pyroxene, metallic iron \\
                & Ureilite              & olivine, pigeonite, graphite, diamond \\[0.5ex]
\hline \noalign{\vspace{0.5ex}}
EH/EL/Aubrite   & EH                    & enstatite, metallic iron, niningerite \\
                & EL                    & enstatite, metallic iron, alabandite \\
                & Aubrite               & enstatite \\[0.5ex]
\hline \noalign{\vspace{0.5ex}}
ACA/LOD         & Acapulcoite/Lodranite & low-Ca pyroxene, high-Ca pyroxene, olivine, metallic iron \\[0.5ex]
\hline \noalign{\vspace{0.5ex}}
IAB/IIAB        & Iron                  & metallic iron (kamacite, taenite) \\[0.5ex]
\hline \noalign{\vspace{0.5ex}}
EUC/DIO/HOW     & HED                   & low-Ca pyroxene, high-Ca pyroxene, plagioclase \\[0.5ex]
\hline
\end{tabular*}
\vspace{1ex}
\caption{Meteorite classes used in this study, mapped from the 8 Dyar groups to our 16 groups/classes, with representative minerals from \citet{burbinebook} and \citet{weisberg2006meteorites}.\label{tab:mineralogies}}
\end{table*}

\subsection{Augmentation}
\label{sec:augmentation}
To address class imbalance, we evaluated two training-fold augmentation strategies: Principal Component Analysis (PCA) and the Synthetic Minority Oversampling Technique (SMOTE) \citep{cellino2020ground, penttila2021taxonomy, SMOTE}. In each PCA or SMOTE run, the training data were first capped at 200 spectra per class by randomly downsampling any class above that size. Classes below 200 were then brought to 200 using the corresponding augmentation procedure described below. The unaugmented baseline retained the original class counts. Thus, the 200-sample target applied to the augmented training conditions, not to the baseline.

\subsubsection{Principal Component Analysis (PCA)}

Principal Component Analysis (PCA) is typically used for dimensionality reduction; however, it can also be applied as an augmentation technique in order to synthesize new training data and evaluate it alongside other oversampling strategies.

For the PCA condition, we fit a separate PCA model to each class in the training partition after applying the 200-sample cap. Let the class spectra form the matrix $\mathbf{X}\in\mathbb{R}^{n\times d}$, with each spectrum and the class mean $\boldsymbol{\mu}$ represented as a row vector in $\mathbb{R}^{1\times d}$. PCA gives a component matrix $\mathbf{V}\in\mathbb{R}^{d\times q}$, whose columns are the retained eigenvectors, and corresponding explained variances $\lambda_i$. We retained the maximum number of components allowed by the training sample and feature counts, $q=\min(n,d)$.

For each synthetic spectrum, we randomly selected a base training spectrum $\mathbf{x}$ and projected it into PCA space:
\begin{equation}
    \mathbf{z} = (\mathbf{x} - \boldsymbol{\mu}) \mathbf{V},
\end{equation}
where $\mathbf{z}\in\mathbb{R}^{1\times q}$. Independent Gaussian noise was added to each component. We use $0.6\sqrt{\lambda_i}$ as the noise standard deviation, so equivalently
\begin{equation}
    \epsilon_i \sim \mathcal{N}\left(0, \left(0.6\sqrt{\lambda_i}\right)^2\right).
\end{equation}
The perturbed score vector is $\mathbf{z}_{new}=\mathbf{z}+\boldsymbol{\epsilon}$, which is mapped back to wavelength space by
\begin{equation} \label{eq:pca_inv}
    \mathbf{x}_{new} = \mathbf{z}_{new}\mathbf{V}^T + \boldsymbol{\mu}.
\end{equation}
PCA perturbations follow the observed class directions, but the procedure does not impose physical constraints on the generated spectra.

\subsubsection{Synthetic Minority Oversampling Technique (SMOTE)}

For the SMOTE condition, we applied SMOTE to the 432-channel training spectra after the same class cap. For classes with at least two training spectra, SMOTE identifies nearest neighbors in wavelength-feature space and creates samples by interpolation. The neighbor count was set adaptively from the smallest eligible class in that training partition, with a minimum of one and a maximum of five.  For a selected spectrum $\mathbf{x}_i$ and one of its neighbors $\mathbf{x}_{neighbor}$, the synthetic spectrum is
\begin{align*}
    \mathbf{x}_{new} &= \mathbf{x}_i + \delta (\mathbf{x}_{neighbor} - \mathbf{x}_i) \\
    &= (1 - \delta)\mathbf{x}_i + \delta \mathbf{x}_{neighbor},
\end{align*}
where $\delta\sim\mathcal{U}(0,1)$. These are feature-space interpolations; the procedure does not independently verify that a generated spectrum is physically plausible.

\begin{figure*}[t!]
    \centering

    \includegraphics[width=\linewidth]{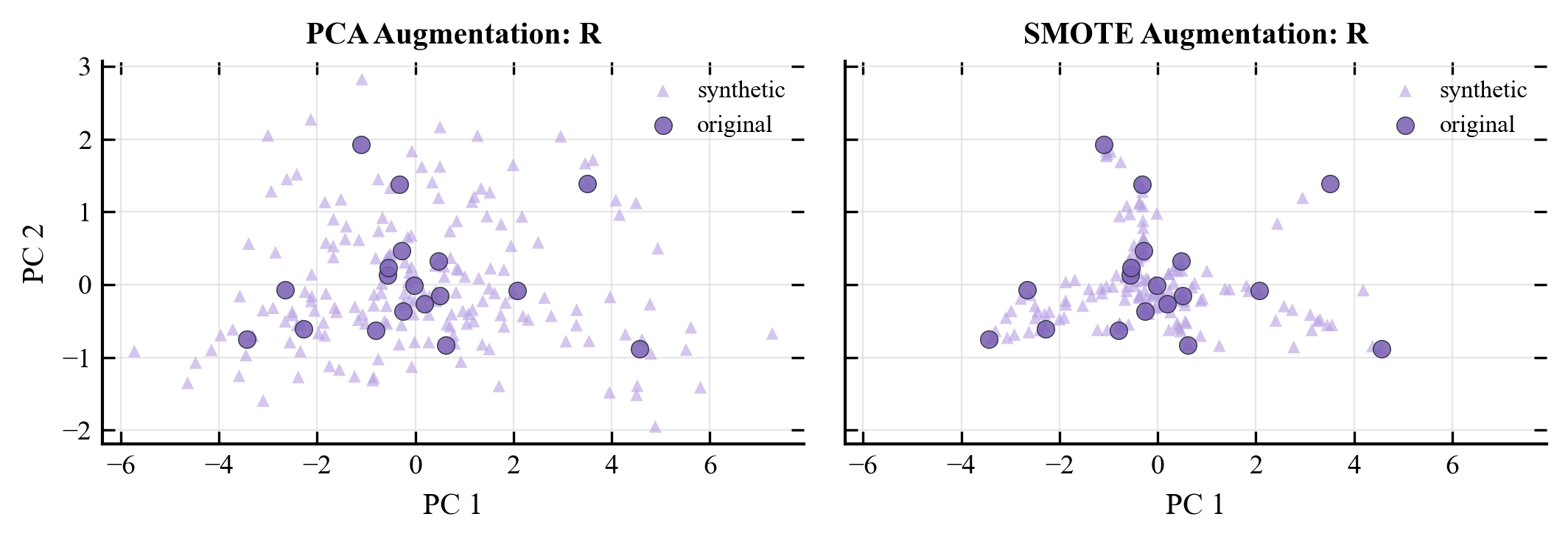}

    \vspace{0.5em}

    \includegraphics[width=\linewidth]{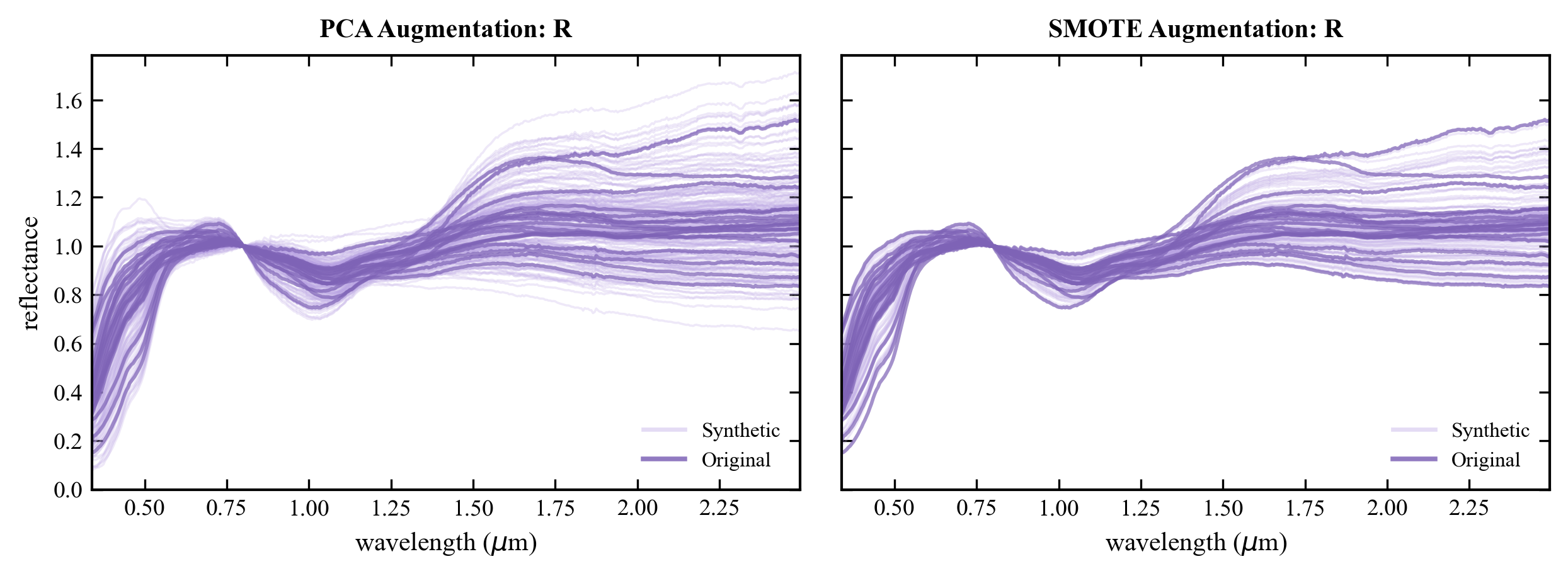}
    \caption{A comparison of synthetic data generated for the R meteorite class using PCA and SMOTE. The top panels show samples in principal-component space. The bottom panels show the corresponding reflectance spectra: PCA adds noise along principal-component directions, whereas SMOTE interpolates between neighboring training spectra.}
    \label{fig:augment}
\end{figure*}

Figure~\ref{fig:augment} compares the two augmentation strategies in principal-component and wavelength space. PCA perturbations can produce a broader spread of spectra and may generate unrealistic outliers because no physical constraints are imposed. SMOTE places new samples on line segments between a training spectrum and one of its nearest neighbors; this limits each interpolation to the local feature-space neighborhood but does not guarantee physical plausibility. PCA samples are inverse-transformed to the original wavelength space, and SMOTE operates directly in that space. Thus, both augmentation methods provide 432-channel spectra to the classifiers; they do not reduce the classifier input dimensionality. QDA and KFDA apply their own dimensionality reduction as part of the classifier (see Section~\ref{sec:models}).

\subsection{Model Evaluation}

We evaluated the models using nested, meteorite-sample-grouped cross-validation (Figure~\ref{fig:preprocessing}). Group identifiers were constructed within each normalized class using the meteorite sample number parsed from each filename, ignoring source prefixes. When a sample number could not be parsed, spectra with identical normalized values were grouped using an exact-spectrum hash. Thus, spectra sharing a parsed sample identifier or an exact spectrum were kept in the same fold. An outer 5-fold \texttt{StratifiedGroupKFold} split held out one group-stratified fold for testing. Within each outer-training set, a 4-fold \texttt{StratifiedGroupKFold} split selected the Ridge regularization strength ($\alpha$) using balanced accuracy pooled across the inner validation folds. For PCA- and SMOTE-augmented runs, class capping and augmentation were performed separately within each inner-training partition. Inner validation spectra were used only for evaluation. After selecting $\alpha$, the chosen augmentation strategy and all learned transformations were refitted using the full outer-training set, then evaluated on the untouched outer-test fold. No outer-test spectra were augmented or used to fit the model. We combined predictions from the five outer-test folds and calculated overall and balanced accuracy from those out-of-fold predictions.

\section{Machine Learning Models} \label{sec:models}

In order to find the best computational framework for mineralogical classification, we apply three different types of machine learning algorithms. We began with discriminant models utilized in \citet{dyar2023ml}, then moved on to ensemble and deep learning baselines typical of contemporary asteroid taxonomy studies \citep[\eg][]{klimczak2022comparison}, and ultimately tested variations of the Random Convolutional Kernel Transform (ROCKET).

\subsection{Classical Discriminant Models}

To benchmark performance, we first established a baseline using the four models from \citet{dyar2023ml}, namely Support Vector Machines (SVMs), Logistic Regression (LR), Kernel Fisher Discriminant Analysis (KFDA), and Quadratic Discriminant Analysis (QDA). These models are historically favored for their interpretability but heavily rely on explicit geometric and statistical assumptions. Background information on SVMs, LR, and QDA can be found in \citet{hastie2009elements}, while background information for KFDA can be found in \citet{mika2001mathematical}.

Logistic Regression is a linear classifier that models the probability of a spectrum belonging to a specific meteorite class. It first computes a linear combination of the input wavelength channels and the corresponding learned weights to calculate the log-odds. To handle multi-class classification, these log-odds are mapped to a probability distribution between 0 and 1 using a softmax function. Although logistic regression is highly interpretable, it treats each input value as an independent variable. As adjacent wavelength channels in a spectrum are highly correlated and make up key features such as absorption bands and spectral slopes, Logistic Regression is highly susceptible to multicollinearity. This often leads to unstable coefficients when classifying across a high-dimensional space.

The Support Vector Machine (SVM) algorithm attempts to find the optimal mathematical hyperplane that separates different meteorite classes while maximizing the margin (the distance between the hyperplane and the nearest data points of any class). Because spectral boundaries are rarely linear, we used SVMs with a Radial Basis Function (RBF) kernel. This kernel was chosen because it is the most commonly used kernel and is able to handle many different types of data well. Rather than computing the coordinates of the data in a higher-dimensional space, the RBF kernel applies the kernel trick to calculate the similarity between two spectra. This mathematical projection allows the model to evaluate the data in a more complex space, making it possible to draw curved, non-linear boundaries between overlapping meteorite classes. While powerful, SVMs are computationally expensive to scale and require exhaustive hyperparameter tuning in order to optimize parameters to prevent severe overfitting on overlapping classes, which is frequent in spectral datasets.

Kernel Fisher Discriminant Analysis (KFDA) is a non-linear extension of traditional Fisher's Linear Discriminant Analysis. It seeks to find an optimal mathematical projection vector that maximizes the variance between different meteorite classes while also minimizing the variance within the same class. By applying the kernel trick, KFDA maps the spectra into a high-dimensional feature space and maximizes the Fisher criterion. This allows KFDA to resolve non-linear spectral overlaps that classical linear models have trouble separating. In our implementation, we approximate this behavior with an RBF-kernel PCA projection (eight components) followed by standard Linear Discriminant Analysis, rather than solving the full generalized Fisher eigenproblem directly; we refer to this approximation as KFDA throughout.

Quadratic Discriminant Analysis (QDA) is a generative model that assumes each class generates data according to a multivariate Gaussian distribution. To classify an unknown spectrum, QDA assigns it to the meteorite class that maximizes a discriminant function. Unlike Linear Discriminant Analysis (LDA), which assumes all classes share the exact same covariance matrix, QDA allows each meteorite class to have its own distinct covariance matrix. This formulation provides highly flexible, quadratic decision boundaries. However, estimating a separate $432 \times 432$ covariance matrix for every individual meteorite class requires calculating tens of thousands of parameters per group, which often leads to severe overfitting in scenarios with limited training data. To make this useable on our dataset, we first project the spectra onto their leading eight principal components before fitting QDA, trading some resolution for stable covariance estimates.

\subsection{Machine Learning Baselines}

To overcome the strict geometric assumptions of classical models, we also evaluated four advanced machine learning baselines that are routinely deployed in modern astronomical and spectroscopic classification tasks \citep[\eg][]{klimczak2022comparison}, namely Random Forests \citep{RF}, Gradient Boosting (XGBoost) \citep{XGBoost}, Multi-Layer Perceptrons (MLPs), and One-Dimensional Convolutional Neural Networks (1D-CNNs).

Random Forests are a robust ensemble learning method that works by creating many decision trees during training and outputting the mode of the classes (majority voting) for the final classification. To prevent individual trees from memorizing the training data, the algorithm utilizes bootstrap aggregating (bagging) alongside random feature selection at each node split. In the context of our dataset, this means each split evaluates only a random subset of the 432 wavelength channels, preventing any single absorption feature from biasing the entire ensemble. Rather than calculating geometric distances, Random Forests partition the spectral data using hierarchical if-then logic. This makes them capable of capturing highly non-linear spectral boundaries, resilient to instrumental noise, and immune to the multicollinearity issues that affect Logistic Regression.

Unlike Random Forests, which build independent trees in parallel, XGBoost builds decision trees sequentially. Each new tree is explicitly trained to predict and correct the residual errors of the entire ensemble that preceded it. To control the complexity of the trees, XGBoost is highly optimized and incorporates strict regularization penalties into its objective function at each iteration. This sequential gradient boosting process requires careful tuning of the learning rate to avoid overfitting during training.

The Multi-Layer Perceptron is the most common type of Feed-Forward Neural Network used today. It consists of an input layer (432 nodes), several hidden layers composed of dense, fully connected artificial neurons, and an output layer. The complex, non-linear mapping between layers is achieved by multiplying the previous layer's output by a learned weight matrix and applying a non-linear activation function, typically a sigmoid or a rectified linear unit. Through the process of backpropagation, the network updates these weights and biases to learn the mappings between the input spectrum and the target meteorite class. However, because every neuron in a given layer is connected to every neuron in the subsequent layer, MLPs contain an enormous number of learnable parameters. In scenarios with limited data, the MLP lacks the amount of data necessary to generalize without memorizing the training set and overfitting on the data.

To address the parameter explosion of MLPs, 1D-CNNs utilize localized mathematical filters (kernels) that slide across the 1D sequential spectrum. These filters perform discrete convolutions, which compute the dot product between the kernel weights and a local region of the input spectrum at each position. This operation allows the network to automatically detect spatially invariant features, such as the shape of a pyroxene absorption band, regardless of where it occurs on the wavelength axis, without as many parameters as MLPs.

\subsection{Random Convolutional Kernel Transform (ROCKET) \& Variations}
To bridge the gap between the powerful feature-extraction capabilities of convolutional networks and the data efficiency of linear models, we implemented the Random Convolutional Kernel Transform (ROCKET) architecture and its advanced variants \citep[\eg][]{dempster2020rocket}. Because reflectance spectra are fundamentally 1D sequential data and mathematically analogous to time-series data, these architectures are highly suitable for spectroscopic classification. Specifically, we evaluated the foundational ROCKET algorithm alongside its highly optimized extensions, namely MiniRocket and MultiRocket.

\subsubsection{ROCKET}
Rather than using computationally expensive gradient descent to iteratively train convolutional filters, ROCKET immediately generates 10,000 random convolutional kernels. For each kernel, the parameters are strictly sampled from defined mathematical distributions as established by \citet{dempster2020rocket}:
\begin{itemize}
    \item \textbf{Length ($l_{kernel}$):} Sampled randomly from $\{7, 9, 11\}$ with equal probability.
    \item \textbf{Weights ($\omega$):} Sampled from a standard normal distribution, $w \sim \mathcal{N}(0,1)$, and subsequently mean-centered such that $\omega = w - \bar{w}$.
    \item \textbf{Bias ($b$):} Sampled from a continuous uniform distribution, $b \sim \mathcal{U}(-1, 1)$.
    \item \textbf{Dilation ($d$):} Sampled on an exponential scale $d = \lfloor 2^x \rfloor$, where $x \sim \mathcal{U}\left(0, \log_2 \frac{l_{input}-1}{l_{kernel}-1}\right)$, ensuring the effective length of the dilated kernel does not exceed the input spectrum length ($l_{input} = 432$).
\end{itemize}

When a random kernel $\omega$ is applied to an input spectrum $X$, the convolution operation computes a sliding dot product. The result at position $i$ is calculated as
\[
X_{i} \ast \omega = \sum_{j=0}^{l_{kernel}-1} X_{i+(j \times d)} \times \omega_{j}.
\]
Adding the randomized bias term yields the final feature map value at that position: $Z[i] = (X_i \ast \omega) + b$.

From each of the 10,000 resulting feature maps, ROCKET extracts exactly two mathematical features, transforming the 432-channel spectrum into a 20,000-dimensional feature vector $\mathbf{f}$:
\begin{enumerate}
    \item \textbf{Maximum Value (Max Pooling):} Captures the strongest geometric match between the kernel and the spectrum (e.g., localizing the deepest point of an absorption band), which is given as
    \[
    f_{max} = \max_{i} Z[i].
    \]
    \item \textbf{Proportion of Positive Values (PPV):} Measures how frequently the kernel's pattern appears across the entire spectrum, effectively capturing global trends like the overall continuum slope. If $N$ is the length of the feature map and $I$ is the indicator function, $f_{PPV}$ is given as
    \[
    f_{PPV} = \frac{1}{N} \sum_{i=1}^{N} I(Z[i] > 0).
    \]
\end{enumerate}

Before classification, the ROCKET feature vectors were scaled with a standard scaler without centering. We then used a Ridge Classifier with balanced class weights. A class-specific objective is
\[
\mathcal{L}(\boldsymbol{\beta}_c,a_c) = \sum_{m=1}^{M} s_m\left(y_{mc} - a_c - \boldsymbol{\beta}_c^T \mathbf{f}_m\right)^2 + \alpha \|\boldsymbol{\beta}_c\|^2,
\]
where $a_c$ is the intercept, $s_m$ is the class-balancing weight for training spectrum $m$, and $\alpha$ is the Ridge penalty. The regularization parameter was selected from 13 logarithmically spaced values between $10^{-6}$ and $10^6$ using the inner grouped validation procedure. The predicted class is the one with the highest decision score. The $L_2$ penalty shrinks coefficients but does not perform feature selection by setting coefficients exactly to zero. In addition to standard ROCKET, we evaluated MiniRocket and MultiRocket.

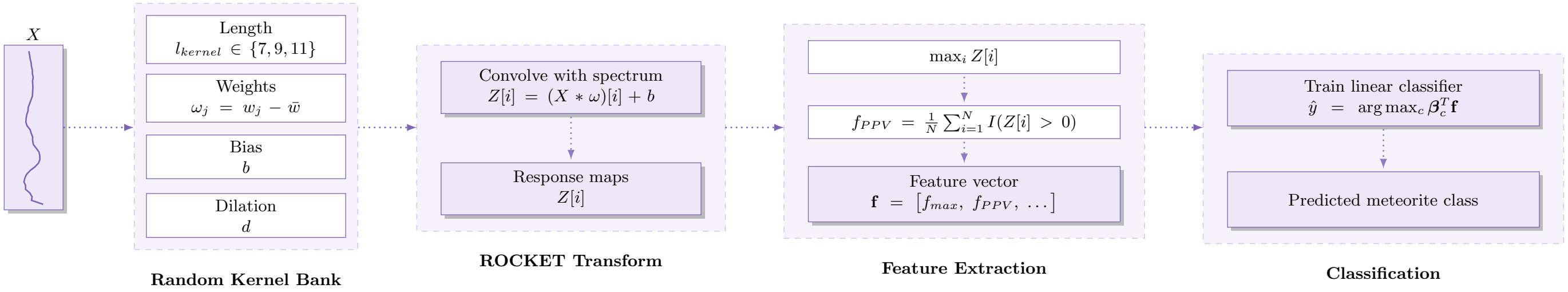
\begin{figure*}
\centering

\resizebox{\textwidth}{!}{%
\begin{tikzpicture}[transform shape]

\def\stagegap{1.55}

\node (input) [spectrumbox] at (0.25,0) {};

\node[font=\small] at ($(input.north)+(0,0.2)$) {$X$};

\begin{scope}[shift={($(input.center)+(0.18,-1.44)$)}, x=-0.38cm, y=0.66cm]
  \draw[figurepurple, thick]
    plot coordinates {
      (0.000,0.000) (0.575,0.111) (0.547,0.212) (0.661,0.323)
      (0.869,0.424) (0.871,0.535) (0.950,0.636) (0.904,0.747)
      (0.825,0.848) (0.644,0.959) (0.415,1.060) (0.231,1.171)
      (0.164,1.272) (0.169,1.383) (0.206,1.484) (0.347,1.595)
      (0.484,1.696) (0.522,1.807) (0.521,1.908) (0.593,2.019)
      (0.646,2.119) (0.797,2.231) (0.856,2.331) (0.843,2.442)
      (0.812,2.543) (0.749,2.654) (0.741,2.755) (0.666,2.866)
      (0.600,2.967) (0.531,3.078) (0.523,3.179) (0.511,3.290)
      (0.513,3.391) (0.527,3.502) (0.496,3.603) (0.532,3.714)
      (0.539,3.815) (0.582,3.926) (0.597,4.027) (0.648,4.138)
      (0.670,4.239) (0.709,4.350)
    };
\end{scope}

\node (k1) [smallbox, anchor=west]
  at ($(input.east)+(\stagegap,1.65)$)
  {Length\\$l_{kernel} \in \{7,9,11\}$};

\node (k2) [smallbox, anchor=west]
  at ($(input.east)+(\stagegap,0.55)$)
  {Weights\\$\omega_j=w_j-\bar{w}$};

\node (k3) [smallbox, anchor=west]
  at ($(input.east)+(\stagegap,-0.55)$)
  {Bias\\$b$};

\node (k4) [smallbox, anchor=west]
  at ($(input.east)+(\stagegap,-1.65)$)
  {Dilation\\$d$};

\begin{pgfonlayer}{background}
  \node[
    draw=figurepurplemid,
    dashed,
    fill=figurepurple!8,
    inner sep=0.22cm,
    fit=(k1)(k4)
  ] (kernelbank) {};

  \coordinate (kg-bottommid) at (kernelbank.south);
\end{pgfonlayer}

\node[
  font=\small\bfseries,
  text=black
] at ($(kg-bottommid)+(0,-0.55)$) {Random Kernel Bank};

\coordinate (kg-leftmid) at ($(kernelbank.west |- input.east)$);
\coordinate (kg-rightmid) at ($(kernelbank.east |- input.east)$);

\node (slide) [box, anchor=west]
  at ($(kg-rightmid)+(\stagegap,0.75)$)
  {Convolve with spectrum\\$Z[i]=(X*\omega)[i]+b$};

\node (maps) [box, anchor=west]
  at ($(kg-rightmid)+(\stagegap,-1.15)$)
  {Response maps\\$Z[i]$};

\draw[softarrow, -latex] (slide.south) -- (maps.north);

\groupbox{slide}{slide}{maps}{maps}{tg}

\node[
  font=\small\bfseries,
  text=black
] at ($(tg-bottommid)+(0,-0.55)$) {ROCKET Transform};

\coordinate (tg-leftmid) at ($(tg-left |- input.east)$);
\coordinate (tg-rightmid) at ($(tg-right |- input.east)$);

\node (maxf) [wideinner, anchor=west]
  at ($(tg-rightmid)+(\stagegap,1.32)$)
  {$\max_i Z[i]$};

\node (ppv) [wideinner, anchor=west]
  at ($(tg-rightmid)+(\stagegap,0.1)$)
  {$f_{PPV}=
  \frac{1}{N}\sum_{i=1}^{N} I(Z[i]>0)$};

\node (vector) [widebox, anchor=west]
  at ($(tg-rightmid)+(\stagegap,-1.25)$)
  {Feature vector\\
   $\mathbf{f}=
   \big[
   f_{max},\ f_{PPV},\
   \ldots
   \big]$};

\draw[softarrow, -latex] (maxf.south) -- (ppv.north);
\draw[softarrow, -latex] (ppv.south) -- (vector.north);

\groupbox{maxf}{maxf}{vector}{vector}{fg}

\node[
  font=\small\bfseries,
  text=black
] at ($(fg-bottommid)+(0,-0.55)$) {Feature Extraction};

\coordinate (fg-leftmid) at ($(fg-left |- input.east)$);
\coordinate (fg-rightmid) at ($(fg-right |- input.east)$);

\node (classifier) [widebox, anchor=west]
  at ($(fg-rightmid)+(\stagegap,0.55)$)
  {Train linear classifier\\
   $\hat{y}=
   \arg\max_c
   \boldsymbol{\beta}_c^T\mathbf{f}$};

\node (output) [widebox, anchor=west]
  at ($(fg-rightmid)+(\stagegap,-1.35)$)
  {Predicted meteorite class};

\draw[softarrow, -latex] (classifier.south) -- (output.north);

\groupbox{classifier}{classifier}{output}{output}{cg}

\node[
  font=\small\bfseries,
  text=black
] at ($(cg-bottommid)+(0,-0.55)$) {Classification};

\coordinate (cg-leftmid) at ($(cg-left |- input.east)$);

\draw[arrow, -latex] (input.east) -- (kg-leftmid);
\draw[arrow, -latex] (kg-rightmid) -- (tg-leftmid);
\draw[arrow, -latex] (tg-rightmid) -- (fg-leftmid);
\draw[arrow, -latex] (fg-rightmid) -- (cg-leftmid);

\end{tikzpicture}%
}

\caption{The pipeline used by ROCKET models to classify spectra.}
\label{fig:rocket_pipeline}
\end{figure*}

\subsubsection{MiniRocket}
MiniRocket is an almost-deterministic variant of ROCKET \citep{dempster2021minirocket}. It uses 84 fixed length-nine kernel patterns with weights drawn from $\{-1,2\}$ and applies them across multiple dilations. These patterns generate features at different scales, from narrow absorption features to broad continuum slopes.

For each of the 9,996 resulting feature maps, MiniRocket extracts the Proportion of Positive Values (PPV), as defined previously. This approach allows MiniRocket to project a spectrum into a 9,996-dimensional feature space extremely efficiently, which is then evaluated by the Ridge Classifier.

\subsubsection{MultiRocket}
MultiRocket expands upon the MiniRocket architecture \citep{tan2022multirocket} but does not reuse MiniRocket's full set of 9,996 kernel--dilation combinations. Instead, it draws from its own, smaller set of approximately 6,250 fixed kernel--dilation combinations, applied to both the raw reflectance spectrum $X$ and its mathematical first derivative $X'.$ Analyzing the derivative allows the model to evaluate the rate of change and the localized slopes of the absorption bands:
\[
X'[i] = X[i] - X[i-1].
\]

Furthermore, instead of relying only on the PPV, MultiRocket extracts four distinct pooling features per convolution:
\begin{enumerate}
    \item \textbf{Proportion of Positive Values (PPV):} As defined previously.
    \item \textbf{Mean of Positive Values (MPV):} Calculates the average magnitude of the geometric matches, determining the strength of an absorption feature:
    \[
    f_{MPV} = \frac{\sum_{i} Z[i] \cdot I(Z[i] > 0)}{\sum_{i} I(Z[i] > 0)}.
    \]
    \item \textbf{Mean of Indices of Positive Values (MIPV):} Captures the spatial location (wavelength position) where the kernel predominantly matches.
    \item \textbf{Longest Stretch of Positive Values (LSPV):} Measures the maximum consecutive sequence of positive matches.
\end{enumerate}

By applying these four operators across the original spectrum and its derivative, MultiRocket projects each 432-channel spectrum into a massive feature space of approximately 50,000 dimensions. While this drastically increases computational memory requirements, the inclusion of the first derivative and multiple pooling features provides the Ridge Classifier with a more detailed topological map of the meteorite spectrum.

\section{8-Group Framework}

Before applying the more complex ROCKET classification on sixteen meteorite groups, we established a baseline using the taxonomic framework developed by \citet{dyar2023ml}. In their work, Dyar et al. demonstrated that meteorites could be broadly aggregated into eight major mineralogical groups based on fundamental geochemical similarities: (1) CM/C2/CR; (2) CO/CV; (3) CK/R/brachinite; (4) H/L/LL/ureilite; (5) EH/EL/aubrite; (6) acapulcoite/lodranite; (7) IAB/IIAB (irons); and (8) eucrite/diogenite/howardite (HEDs).

We replicated this grouping to analyze the performance of our convolutional kernel methods against foundational linear models. On this 8-group testing, traditional approaches such as Logistic Regression perform exceptionally well, achieving an overall accuracy of approximately 0.89. On this 8-group classification task, overall accuracy increased from approximately 0.89 with Logistic Regression to approximately 0.92 with the ROCKET-family models. This modest observed increase is consistent with convolutional kernel transforms capturing useful spectral patterns, although we did not test whether the difference is statistically significant. The result suggests these methods may help distinguish broad mineralogical divisions.

\section{16-Group Framework}

To evaluate the efficiency of our proposed methodology, we compared the performance of our ROCKET architectures against two established tiers of machine learning models: classical discriminant models and modern non-linear baselines. Across all models, we tracked both overall accuracy (to measure general predictive power) and balanced accuracy (to ensure the models were not simply overfitting to majority classes). Furthermore, to provide a granular assessment of class-specific performance, we calculated precision, recall, and the F1-score for each model. To formally define these metrics, we use True Positives ($TP$), False Positives ($FP$), and False Negatives ($FN$). Precision measures the proportion of positive identifications that were actually correct:
\[
\text{Precision}=\frac{TP}{TP+FP}.
\]
Recall (also known as Sensitivity) measures the proportion of actual positives that were identified correctly:
\[
\text{Recall}=\frac{TP}{TP+FN}.
\]
The F1-Score is the harmonic mean of precision and recall, providing a single metric that balances both concerns, which is particularly useful in imbalanced datasets:
\[
\text{F1-Score}=2\times\frac{\text{Precision}\times\text{Recall}}{\text{Precision}+\text{Recall}}.
\]
Tracking these metrics provides deeper insight into how effectively each model minimizes false positives and false negatives. The results demonstrate a clear improvement in classification capability, implying that the ROCKET models are able to capture the features of the spectra more effectively. A full table showing the balanced accuracies of each model is shown in Table~\ref{tab:balanced_accuracy}.

\begin{table*}[t]
\centering
\scriptsize
\begin{tabular*}{\textwidth}{@{\extracolsep{\fill}}lccccccccccc}
\hline \noalign{\vspace{1ex}}
\textbf{Augmentation} & \textbf{LR} & \textbf{SVM} & \textbf{QDA} & \textbf{KFDA} & \textbf{RF} & \textbf{XGBoost} & \textbf{MLP} & \textbf{1D-CNN} & \textbf{ROCKET} & \textbf{MiniRocket} & \textbf{MultiRocket} \\[1ex]
\hline \noalign{\vspace{1ex}}
Baseline & 0.714 & 0.696 & 0.625 & 0.362 & 0.597 & 0.634 & 0.687 & 0.134 & 0.761 & 0.772 & 0.758 \\[1.5ex]
PCA & 0.729 & 0.738 & 0.632 & 0.536 & 0.695 & 0.694 & 0.744 & 0.092 & \textbf{0.812} & 0.758 & 0.764 \\[1.5ex]
SMOTE & 0.735 & 0.732 & 0.588 & 0.534 & 0.655 & 0.645 & 0.709 & 0.616 & 0.758 & 0.759 & 0.763 \\[2ex]
\hline
\end{tabular*}
\vspace{1ex}
\caption{Balanced accuracy for the classical discriminant, modern machine-learning, and ROCKET-family classifiers under the baseline, PCA, and SMOTE training conditions. Scores are calculated from pooled out-of-fold predictions in the nested, meteorite-grouped five-fold cross-validation.\label{tab:balanced_accuracy}}
\end{table*}

\subsection{Classical Discriminant Models}
Our initial baseline evaluated the classical discriminant models utilized in prior taxonomies. We found Logistic Regression (LR) to be one of the most stable traditional algorithms, as seen previously in \citet{dyar2023ml}. When paired with no augmentation (Baseline), LR achieved a balanced accuracy of 0.714. The application of SMOTE yielded a slight increase in balanced accuracy to 0.735. This modest performance boost suggests that generating synthetic minority spectra may help reinforce the linear decision boundaries for underrepresented classes, potentially offering better class representation in the feature space rather than blurring it.

Similarly, PCA-based augmentation applied prior to LR resulted in a comparable, marginal improvement in balanced accuracy, rising to 0.729. This implies that synthesizing additional minority-class spectra along the natural variance axes of each class is generally sufficient to help LR distinguish minority classes without sacrificing performance on the majority classes.
Quadratic Discriminant Analysis (QDA) achieved a baseline balanced accuracy of 0.625. Applying PCA-based augmentation provided a very slight bump to 0.632. Because QDA estimates a separate covariance matrix for every class (within the 8-principal-component subspace), its performance is sensitive to the number of training samples available per class; by synthesizing additional minority-class spectra, PCA augmentation modestly increases this effective sample size, which may help stabilize QDA's covariance estimates. However, balanced accuracy dropped to 0.588 under SMOTE. This points to the possibility that SMOTE's linearly interpolated synthetic spectra produce less useful covariance structure than PCA's noise-based perturbation, causing QDA to struggle more with the rarer meteorite groups.

Support Vector Machine (SVM) and Kernel Fisher Discriminant Analysis (KFDA) models showed more noticeable improvements when paired with transformations. SVM achieved a baseline balanced accuracy of 0.696, reaching 0.738 under PCA augmentation, slightly ahead of LR's best result of 0.735, and 0.732 under SMOTE, marginally below LR's own SMOTE result of 0.735. KFDA started with the lowest baseline performance among traditional models at 0.362, but saw substantial gains from augmentation, jumping to 0.536 under PCA and 0.534 under SMOTE. As different meteorite taxonomies share continuous continuum slopes and subtle variations in mineralogical composition, the classes do not form well-defined clusters in the feature space. Projecting these spectral boundaries into higher-dimensional spaces natively introduces mathematical distortions rather than separation. However, expanding the training set through either PCA-based augmentation or SMOTE's targeted synthetic generation proved beneficial in mitigating these issues, even if KFDA ultimately did not match the baseline stability of SVM or Logistic Regression.

\subsection{Modern Machine Learning Baselines}

To overcome the strict geometric assumptions of classical models, we evaluated advanced machine learning baselines routinely deployed in modern classification tasks.

The non-linear and deep learning models demonstrated varying degrees of success, with the Multi-Layer Perceptron (MLP) establishing the strongest performance among them when paired with PCA, achieving a balanced accuracy of 0.74 (an improvement over its baseline of 0.69). Tree-based ensemble methods generally fell slightly short of the MLP's peak balanced accuracy, but they still showed notable improvements under augmentation. Random Forest achieved a baseline balanced accuracy of 0.60, which improved to 0.66 with SMOTE and reached 0.70 under PCA. Similarly, XGBoost started at a baseline of 0.63, saw a marginal increase to 0.65 with SMOTE, and peaked at 0.69 with PCA.

While Random Forest utilizes parallel bagging and XGBoost relies on sequential gradient boosting, both architectures construct orthogonal, axis-aligned decision splits. Because the 16 meteorite groups share highly overlapping spectral boundaries, raw spectral data can be challenging to partition efficiently. Rather than altering the feature space, PCA-based augmentation appears to have given the tree algorithms enough additional minority-class examples, still expressed in the original 432-channel space, to locate cleaner decision boundaries at each split. Conversely, while SMOTE provided some benefit, introducing synthetic minority points into already congested feature spaces may have forced the tree-based algorithms to create deeper branches, potentially limiting their ability to generalize as effectively as they did under PCA.

The 1D-CNN model struggled significantly under the Baseline unaugmented dataset, achieving a balanced accuracy of just 0.13. It experienced a further dip in performance when applied to PCA-augmented data, dropping to 0.09. However, it saw a substantial performance spike under SMOTE, reaching a balanced accuracy of 0.62. This general baseline instability is likely because reflectance spectra consist of smooth, continuous macroscopic curves lacking the sharp, high-frequency spatial transitions that standard convolutional filters are typically designed to detect. This tends to yield suboptimal feature extraction on a limited dataset, though introducing synthetic examples via SMOTE appears to provide the network with enough supplementary data to partially overcome this architectural mismatch.

\subsection{ROCKET Architectures}
\begin{figure}[htbp]
    \centering
    \includegraphics[width=\linewidth]{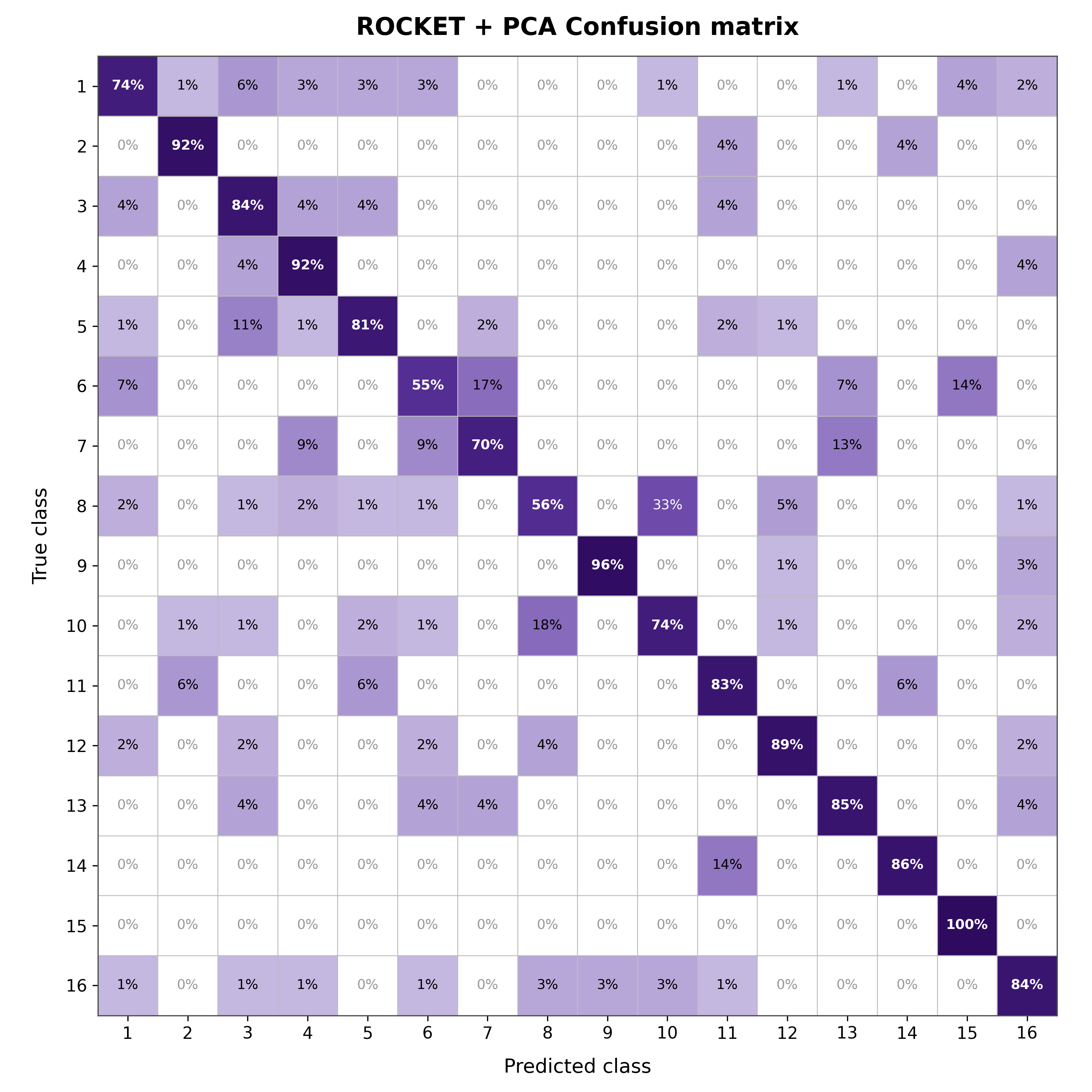}
    \caption{Row-normalized confusion matrix for the ROCKET + PCA classifier across the 16 meteorite groups. The numerical axis labels correspond to the classes in Table~\ref{tab:ROCKETPCA}: (1)~C1/2-ung \& CM, (2)~CK, (3)~CO, (4)~CR, (5)~CV, (6)~EH, (7)~EL, (8)~H, (9)~HED, (10)~L/LL, (11)~R, (12)~Acapulcoite/Lodranite, (13)~Aubrite, (14)~Brachinite, (15)~Iron, and (16)~Ureilite.}
    \label{fig:MRS}
\end{figure}

The Random Convolutional Kernel Transform (ROCKET) variants produced the highest classification accuracies in our study, successfully bridging the gap between deep, non-linear feature extraction and linear stability.

Based on the balanced accuracy metrics, the standard ROCKET model coupled with PCA augmentation achieved the highest performance out of all the models we tested, reaching a peak balanced accuracy of 0.81. MiniRocket evaluated on the baseline dataset also achieved a highly competitive balanced accuracy of 0.77, while MultiRocket achieved balanced accuracies of 0.76 with PCA and 0.76 with SMOTE. By utilizing a large set of random or deterministic convolutional kernels at varying dilations, these ROCKET variants effectively localized both narrow absorption bands and broad continuum slopes without the parameter explosion or optimization challenges typical of other machine learning models. The confusion matrix for ROCKET combined with PCA augmentation is shown in Figure~\ref{fig:MRS}, and the 5-fold cross-validated classification table is provided in Table~\ref{tab:ROCKETPCA}.

\begin{table*}[t]
\centering
\scriptsize
\begin{tabular*}{\textwidth}{@{\extracolsep{\fill}}lccc}
\hline \noalign{\vspace{1ex}}
\textbf{Class} & \textbf{Precision} & \textbf{Recall} & \textbf{F1-Score} \\[1ex]
\hline \noalign{\vspace{1ex}}

C1/2-ung \& CM & 0.944 & 0.740 & 0.830 \\[1.5ex]
CK & 0.815 & 0.917 & 0.863 \\[1.5ex]
CO & 0.420 & 0.840 & 0.560 \\[1.5ex]
CR & 0.611 & 0.917 & 0.733 \\[1.5ex]
CV & 0.817 & 0.807 & 0.812 \\[1.5ex]
EH & 0.516 & 0.552 & 0.533 \\[1.5ex]
EL & 0.640 & 0.696 & 0.667 \\[1.5ex]
H & 0.556 & 0.561 & 0.558 \\[1.5ex]
HED & 0.988 & 0.958 & 0.973 \\[1.5ex]
L/LL & 0.828 & 0.741 & 0.782 \\[1.5ex]
R & 0.682 & 0.833 & 0.750 \\[1.5ex]
Acapulcoite/Lodranite & 0.774 & 0.889 & 0.828 \\[1.5ex]
Aubrite & 0.767 & 0.852 & 0.807 \\[1.5ex]
Brachinite & 0.750 & 0.857 & 0.800 \\[1.5ex]
Iron & 0.622 & 1.000 & 0.767 \\[1.5ex]
Ureilite & 0.727 & 0.836 & 0.778 \\[2ex]

\hline \noalign{\vspace{1ex}}
\textbf{Accuracy} & \multicolumn{2}{c}{} & \textbf{0.794} \\[1.5ex]
\textbf{Macro Avg} & 0.716 & \textbf{0.812} & 0.753 \\[1.5ex]
\textbf{Weighted Avg} & 0.813 & 0.794 & 0.798 \\[2ex]

\hline
\end{tabular*}
\vspace{1ex}
\caption{Classification report for ROCKET + PCA across 16 meteorite classes. The ROCKET + PCA balanced accuracy is 0.812 when classifying into these 16 groups.}
\label{tab:ROCKETPCA}
\end{table*}

This superior balance between general and minority-class prediction stems from the choice of augmentation. By using global variance components from PCA rather than synthetically oversampling minority clusters via SMOTE, the standard architecture avoided over-indexing on localized interpolation noise, preserving robust generalization boundaries for rarer meteorite groups. Conversely, MultiRocket explicitly incorporates additional feature metrics, including the spectral first derivative. This mathematical expansion allows it to evaluate the local rate of change within specific absorption features, such as the asymmetric slopes of the 1-$\mu$m and 2-$\mu$m pyroxene or olivine bands, providing the subsequent classifier with highly descriptive, physically grounded markers to separate structurally similar groups.

While classical models like Support Vector Machines and Logistic Regression reached maximum balanced accuracies of $\sim$0.74, the ROCKET architectures significantly outperformed them, peaking at a balanced accuracy of 0.81 with PCA. This discrepancy highlights ROCKET's structural advantage: it partially resolves and differentiates the highly overlapping, heavily populated majority classes (such as the L/LL/H chondrite complex) that traditionally bottleneck linear classifiers, without sacrificing predictive power on minority groups. As the random kernels project the one-dimensional spectra into a high-dimensional feature space, non-linear physical relationships become linearly separable. The Ridge Classifier at the end of the ROCKET pipeline uses $L_2$ regularization to shrink the coefficients of redundant kernels toward zero. This methodology avoids the multicollinearity issues that plague raw spectral data, establishing the ROCKET framework as a robust pipeline for high-resolution, 16-group taxonomic classification.

\section{Conclusion and Future Work}
Our results demonstrate that combining rigorous preprocessing and augmentation (PCA and SMOTE) with ROCKET feature extraction provides a highly effective framework for classifying meteorite reflectance spectra. Through leveraging 10,000 randomized convolutional kernels, ROCKET successfully captures both localized absorption depths and global continuum slopes without the massive data requirements and overfitting vulnerabilities of traditional machine learning algorithms. Crucially, this architecture bypasses the multicollinearity issues inherent to highly overlapping taxonomic groups, establishing an automated pipeline capable of resolving complex mineralogical similarities. As the volume of spectroscopic data continues to grow, automated frameworks like this will be essential for reducing the manual bottlenecks in meteorite taxonomy.

What, then, limits the accuracy of these classifiers? One possibility is that the available data is simply not enough for the methods applied to them, and our results partly support this. Models that learn many parameters directly from the spectra gained little over simple linear
classifiers: the MLP reached a balanced accuracy of 0.744, barely above Logistic Regression (0.735), and the 1D-CNN reached at most 0.62, and only with SMOTE augmentation. ROCKET performed best, possibly because it learns the fewest parameters from the data. Its convolutional kernels are random and fixed, and only a regularized linear classifier is trained. More features did not help either. MultiRocket, with roughly 50,000 features, did not improve on standard ROCKET, and the three ROCKET variants fall within about 0.05 of one another. In this way, the complexity of the models exceed what 1,300 laboratory spectra can support. Data scarcity alone, however, does not explain where the remaining errors occur. If it did, errors would concentrate in the smallest classes. Instead, several small classes are recovered well (recall of 0.86 for brachinites, 0.89
for acapulcoites/lodranites, and 1.000 for irons; Table~\ref{tab:ROCKETPCA}), while two well-represented groups form the most confused pair: 33\% of H chondrites are classified as L/LL, and 18\% of L/LL chondrites as H (Figure~\ref{fig:MRS}).

The structure of the confusion matrix points instead to a limit on the information that reflectance spectra contain. Misclassifications occur mainly between groups that share the same dominant minerals (Table~\ref{tab:mineralogies}): H and L/LL; EH and EL (17\% of EH classified as
EL); CO and CV (11\% of CV classified as CO); and brachinites and R chondrites (14\%). The groups in each pair are defined largely by properties that visible--near-infrared reflectance detects only weakly or indirectly, such as metal abundance, the Fe content of olivine and pyroxene, sulfide mineralogy, and oxygen isotopes \citep{weisberg2006meteorites}. Among the ordinary chondrites, these differences produce shifts in band centers and band area ratios that overlap
substantially between groups \citep{dunn2010ordinary}. The enstatite chondrites pose a different problem. Their nearly FeO-free enstatite produces weak or absent silicate absorptions, so their spectra are shaped largely by metal and sulfides. This is a likely explanation for why 14\% of EH chondrites are classified as irons, and why the iron class has a precision of only 0.62. Physical texture likely adds to these difficulties. The RELAB spectra include powders of different grain sizes as well as chips and slabs, and grain size and packing alter both absorption-band depth and spectral slope. Normalization at 0.80~$\mu$m removes differences in overall brightness, but does not account for these changes in spectral shape. Band depth and slope are among the few features that separate the most confused groups, and metal abundance, for example, acts mainly on slope. Texture variation within a group may therefore appear similar to compositional differences between groups. Normalization also discards absolute reflectance, which might help separate bright, nearly featureless aubrites and enstatite chondrites from irons. We have not quantified either effect here. Repeating the analysis within fixed particle-size ranges, using RELAB sample metadata, and adding absolute reflectance as an input would test them directly.

Future work will focus on applying this trained classifier directly to telescopic asteroid spectra to map main-belt parent bodies to their terrestrial meteorite analogs. However, to bridge the gap between laboratory meteorites and space-based observations, the algorithms must first be calibrated to account for space weathering. Space weathering by solar wind irradiation and micrometeorite bombardment
produces nanophase metallic iron (npFe$^0$) in the rims of regolith grains;
on silicate-rich (e.g., S-type) asteroids this lowers the albedo, weakens
absorption bands, and reddens the spectral slope \citep{Pieters2000, Hapke2001},
whereas effects on carbonaceous surfaces are weaker and less consistent
\citep{Lantz2017}.

To account for this, we plan to utilize radiative transfer models to mathematically ``weather'' the RELAB training data through applications of Hapke theory. By simulating varying degrees of $\text{npFe}^0$ accumulation, we will force the ROCKET classifier to identify the degraded, reddened equivalents of key mineralogical bands. Successfully training the model on this synthetically weathered data will enable the direct, large-scale classification of asteroid survey data, ultimately providing a deeper understanding of the compositional distribution and evolutionary history of the early solar system.

\begin{acknowledgments}
Thomas H. Burbine and M. Darby Dyar would like to thank the Remote, In Situ, and Synchrotron Studies for Science and Exploration 2 (RISE2) Solar System Exploration Research Virtual Institute (SSERVI) (NASA Grant 80NSSC19M0215) for support.
\end{acknowledgments}

\clearpage

\bibliography{references}{}
\bibliographystyle{aasjournalv7}

\end{document}